\documentclass[10pt,conference,letterpaper]{IEEEtran}
\usepackage[T1]{fontenc}
\usepackage[utf8]{inputenc}
\usepackage{amsmath}
\usepackage{amsthm}
\usepackage{amssymb}
\usepackage{graphicx}
\usepackage[bookmarks=false,
 breaklinks=false,pdfborder={0 0 1},backref=false,colorlinks=false]
 {hyperref}
\hypersetup{
 hidelinks}

\makeatletter

\providecommand{\tabularnewline}{\\}

\@ifundefined{date}{}{\date{}}
\usepackage{amsfonts}
\usepackage{cite}
\usepackage{array}
\usepackage{algorithm}
\usepackage{algorithmic}
\usepackage{subcaption}
\usepackage{stfloats}
\usepackage{wasysym}
\usepackage{xcolor}

\usepackage{xurl}
\makeatother
\usepackage{babel}
\makeatother

\providecommand\theoremname{Theorem}
\theoremstyle{plain}
\newtheorem{thm}{\protect\theoremname}
\providecommand\lemmaname{Lemma}
\newtheorem{lem}{\protect\lemmaname}
\begin{document}
\title{One Test is Enough: Blockchain-Enabled Trustworthy Distributed Computing\vspace{-0.3em}
}
\author{\IEEEauthorblockN{Yuwei~Le$^{1}$, Xintong~Ling$^{2,1,*}$, Kun~Huang$^{2,1}$, Xiaoyang~Zhou$^{3}$,
Guilu~Wu$^{4}$, Jiaheng~Wang$^{2,1}$, Yongming~Huang$^{2,1}$}\IEEEauthorblockA{$^{1}$Purple Mountain Laboratories, Nanjing 211100, China\\
$^{2}$National Mobile Communications Research Laboratory, Southeast
University, Nanjing 211189, China\\
$^{3}$China Mobile Zijin (Jiangsu) Innovation Research Institute
Co., Ltd., Nanjing 210032, China\\
$^{4}$School of Information and Communication Engineering, Hainan
University, Hainan, China\\
Email: yueyuwei@pmlabs.com.cn, xtling@seu.edu.cn, kunhuang@seu.edu.cn,\\
zhouxiaoyang@js.chinamobile.com, guilu.wu@hainanu.edu.cn, jhwang@seu.edu.cn,
huangym@seu.edu.cn}}
\maketitle
\begin{abstract}
The rise of large-scale, interconnected services and applications
has created a pressing demand for distributed computing among a group
of workers that are potentially untrusted. Therefore, trustworthy
computing that ensures results' correctness is critical under such
a decentralized setting. In this work, we present a blockchain-enabled
trustworthy distributed computing framework. In our proposed framework,
a client delegates workloads to a pool of remote workers and verifies
only a small, randomly sampled subset of each worker’s outputs. On-chain
smart contracts automatically enforce payments, refunds, and penalties
according to the sampled verification outcomes. We formulate the client-worker
interaction as a Stackelberg game and derive closed-form expressions
for workers’ best responses and the client’s optimal sampling strategy.
Nash equilibrium analysis reveals that one test is sufficient to ensure
a trustworthy computing process and deter misbehavior. Experiments
verify the effectiveness of one-test verification and illustrate the
efficacy of our proposed sampled verification framework.
\end{abstract}


\section{Introduction}

The last decade has seen significant growth in data-driven, computation-intensive
services that can no longer operate on a single machine \cite{Ling2025,wu2025blockchain}.
Modern recommendation engines, collaborative machine learning (ML),
and online analytics distribute complex tasks across servers, edge
nodes, and user devices \cite{DistributedRecommendation2024,CloudOutsourcing2018}.
In a common distributed computing model, a task originator, i.e.,
a \emph{client}, decomposes a job into multiple sub-tasks and delegates
them to remote compute providers, i.e., \emph{workers}, in exchange
for a payment or reward. Workers execute their assigned sub-tasks
and return the results for aggregation. This model is appealing since
it lets clients access large computational resources without owning
the infrastructure and enables scalability through parallelism. Exploiting
this parallelism is important as the explosive growth of data, heterogeneous
hardware, and cost-efficiency considerations make distributed computing
not just useful but necessary for large-scale intelligent systems
\cite{Wang2021Blockchain6G,ling2019blockchain}.

Practical deployments may involve workers from multiple parties \cite{SelfishWorkers2017,TrustDistributedSystems2021}.
Consequently, the common assumption that workers are fully trustworthy
may become questionable. A rational yet lazy worker may skip part
of the assigned computation, reuse stale results, or fabricate plausible-looking
outputs. Such errors can propagate through downstream services and
compromise reliability and quality-of-service (QoS) \cite{TrustDistributedSystems2021,ReputationOutsourcing2016}.
Beyond laziness, adversarial workers may deliberately manipulate their
updates or datasets. For example, in distributed learning, a small
fraction of compromised workers can initiate data- or model-poisoning
attacks that bias the learned model toward targeted misclassifications
while still passing validation tests \cite{ByzantineKrum2017,CaoLai2019TSP}.
A client must therefore obtain reliable results from a large, heterogeneous
worker pool without losing the computational benefit of delegation
by re-executing every outsourced task.

These risks have motivated extensive research on trustworthy distributed
computing, whose objective is to ensure output correctness or identify
worker misbehavior. Existing approaches can be broadly classified
into four categories: reputation, redundancy, cryptography, and hardware-based
trusted execution. Among them, reputation systems use prior executions
or feedback to score workers \cite{ReputationOutsourcing2016}. However,
these systems cannot guarantee honest behavior in future tasks \cite{Ling2025},
and may face the issues like insufficient historical records for reliable
assessment \cite{ReputationOutsourcing2016}. Redundancy-based approaches
replicate tasks, recompute selected outputs, or audit results \cite{SecureMR2009,BOINC2019,SpotChecking2010,ByzantineFL2022}.
Such checks can improve confidence, but they consume additional computation
and communication. Colluding workers may still return consistent but
incorrect outputs. Cryptographic methods provide verifiable evidence
or protect intermediate data \cite{ZKProofsSurvey2023,GoldreichMicaliWigderson1987,Acar2018}.
Hardware-based trusted execution protects task execution and supports
remote attestation \cite{SGXSecurity2019,ling2020hash}. However,
cryptographic methods may require costly proofs or specialized computation
structures, while trusted platforms remain subject to side-channel
and deployment constraints \cite{SGXSecurity2019,ling2020hash}. Therefore,
low-cost and generic result verification without forfeiting benefit
of delegation remains challenging.

Blockchain offers a useful foundation for coordination and accountability.
As initially proposed by Bitcoin, a decentralized consensus mechanism
maintains a tamper-resistant and publicly auditable ledger \cite{Nakamoto2008}.
The ledger provides a common reference for task records and settlement
outcomes, while smart contracts encode delegation rules and automatically
enforce payments, refunds, and penalties without centralized arbitration.
These properties help promote correct outcomes while remaining compatible
with a wide range of verification mechanisms. 

Existing blockchain-based schemes mainly follow four research lines.
First, challenge-response schemes require workers to commit outputs
before the verifier selectively re-executes or redundantly recomputes
chosen tasks \cite{ProofOfSampling2024,BlockchainVerification2022}.
The blockchain fixes each commitment before the challenge is revealed
and records the dispute outcome. Second, batch-auditing schemes aggregate
commitments or verification results across many tasks \cite{BlockchainDataVerif2020}.
This reduces the repeated interactions required to verify the entire
batch. Third, deposit-enforced mechanisms connect detected misbehavior
to slashing or automated penalties \cite{BlockchainOutsourcing2022}.
Deposits thereby give workers an economic reason to compute honestly.
Fourth, application-specific schemes customize verification for settings
such as spatial crowdsourcing or privacy-sensitive federated learning
\cite{BlockSC2024,ZK_FL_Evenir2021}. These methods exploit specific
structures to improve efficiency or privacy in their target settings.

However, these studies leave three requirements that remain unsolved:
generality across workloads, low verification overhead, and a quantitative
link between auditing and economic deterrence. Challenge-response
schemes may require multiple communication rounds, repeated disclosure
of task data, and additional waiting time before settlement. Batch
auditing reduces interaction frequency but shifts part of verification
burden to on-chain storage and computation as the batch or worker
population grows. Deposit-enforced studies commonly treat the deposit
and audit intensity as parameters rather than jointly analyzing how
a strategic worker responds to both. Application-specific schemes
rely on particular data formats, algorithms, or trust assumptions
and therefore do not readily extend to generic distributed workloads.

To address the above challenge, we propose a blockchain-enabled framework
based on sampled verification for trustworthy distributed computing.
In our framework, a client samples and verifies only a small set of
sub-tasks computed by a pool of workers, while on-chain smart contracts
enforce rewards, refunds, and penalties according to the verification
outcomes. Our framework is applicable to broad classes of problems,
such as optimization and learning, and only requires these tasks to
be decomposable. Meanwhile, we emphasize not only a compact on-chain
footprint but also low client-side verification burden. We prove that,
with an appropriate escrow and sampling policy, only one verification
test can deter a rational worker from cheating. Specifically, our
main contributions are summarized as follows:
\begin{itemize}
\item We design a blockchain-enabled sampled-verification framework for
generic distributed computing. With a Merkle-tree commitment, the
blockchain stores one root per worker and the verifier requests one
compact opening proof for each sampled sub-task; on-chain escrows
then automate penalties and refunds transparently.
\item We formulate the client-worker interaction as a Stackelberg game,
derive the worker's best response, and characterize the client's optimal
sampling policy. We show that, with an appropriate escrow, one-test
sampling by the client and honest computation by the worker form a
Nash equilibrium, which yields strong deterrence with minimal verification
effort.
\item We validate the effectiveness and efficiency of one-test verification
through experiments, and show the payoff-cost trade-offs across a
range of sampling ratios and deposit sizes.
\end{itemize}
The remainder of this paper is organized as follows. Section II presents
the system model. Section III details the proposed framework. Sections
IV and V formulate and analyze the Stackelberg game. Section VI presents
experimental results and Section VII concludes the paper.

\section{System Model}\label{sec:blockchain}

\subsection{Distributed Computing Model}\label{subsec:Distributed-Computing-Model}

\begin{figure}[t]
\centering \includegraphics[width=0.44\textwidth]{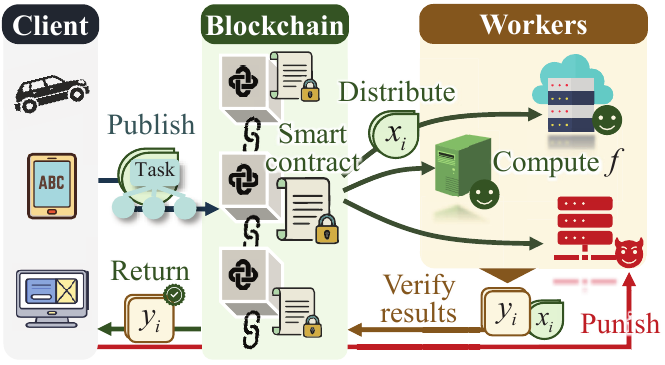}
\caption{Blockchain-enabled distributed computing model.}
\label{fig:model}\vspace{-1em}
\end{figure}
Fig. \ref{fig:model} illustrates a typical distributed computing
scenario between a client and a pool of workers. Every task is decomposed
into many sub-tasks distributed across workers according to a predefined
policy. When a worker receives an assignment of $m$ sub-tasks, it
executes a function on the inputs $x_{i}$ for sub-task $i$, and
then returns the corresponding outputs to the client in exchange for
payments. This process can be represented as 
\begin{equation}
y_{i}=f\left(x_{i}\right),\qquad i=1,\ldots,m,\label{eq:parallel_form}
\end{equation}
where $f\left(\cdot\right)$ is usually provided by the client and
is deterministic or pseudo-random under a fixed seed, such that a
selected result can be recomputed locally from its own input.

We assume that every sub-task can be verified by some certain method,
denoted by the verification function
\begin{equation}
v\left(\hat{y}_{i},x_{i};f\right)\in\left\{ 0,1\right\} .\label{eq:verify_func}
\end{equation}
The verification function outputs $1$ if the result is correct and
$0$ if it is not. $\hat{y}_{i}$ could be the output of $f\left(\cdot\right)$
or some proof of the correct solution, which can be used to verify
the result. Note that we do not restrict how the specific verification
process $v\left(\cdot\right)$ is implemented. There may exist fast
verification algorithms for some specific problems. However, most
practical tasks have no dedicated fast verification methods. (Think
about ML model training or gradient descent.) Anyway, for these generic
tasks, the verification function can be implemented via recomputing
$f\left(\cdot\right)$:
\begin{equation}
v\left(\hat{y}_{i},x_{i};f\right)=\begin{cases}
0 & \text{if }\hat{y}_{i}\neq f\left(x_{i}\right),\\
1 & \text{if }\hat{y}_{i}=f\left(x_{i}\right).
\end{cases}
\end{equation}
The above verification is generic for any type of task, but comes
at a high cost. Therefore, sampling several sub-tasks for verification
can largely reduce the overhead and overall system cost and is therefore
meaningful.

\subsection{Task Decomposability}\label{subsec:Task-Decomposability}

Note that our framework is applicable for generic tasks and only
requires \emph{task decomposability}, i.e., a computation must be
representable by reproducible and individually verifiable sub-tasks.
This property enables the client to re-execute only selected units
while preserving the dependency structure of the overall computation.
In the simplest case, a parallelizable workload consists of independent
units that follow \eqref{eq:parallel_form}. For example, in a
Monte Carlo simulation \cite{ParallelMonteCarlo2000}, the client
uses $m$ random seeds $\left\{ x_{i}\right\} ^{m}_{i=1}$ to generate
$m$ independent sample groups. Sub-task $i$ returns $y_{i}=f\left(x_{i}\right)$,
and the client may aggregate the results as $\bar{y}=m^{-1}\sum^{m}_{i=1}y_{i}$.
For inference with a discriminative model parameterized by $\theta$,
the inputs $\left\{ x_{i}\right\} ^{m}_{i=1}$ are independent queries
and sub-task $i$ returns either the predicted label $y_{i}=\arg\max_{z}p_{\theta}\left(z\mid x_{i}\right)$
or the probability vector $y_{i}=p_{\theta}\left(z\mid x_{i}\right)$
\cite{Vehtari2020EPFramework}. Sub-task $i$ independently returns
a generated sample $y_{i}=f\left(x_{i};\theta\right)$, and the client
collects these outputs as the requested content \cite{Goodfellow2014GAN}.

Note that the decomposability in our context is quite general. A task
with dependencies also fits our framework as long as each sub-task
has a reproducible input-output relation. Our framework can be applied
for the tasks such as federated averaging (FedAvg) \cite{FedAvg2017}.
Workers train their local models in parallel within each communication
round, whereas each worker performs its local epochs sequentially.
Let $x_{i-1}$ be the local model before epoch $i$. Under fixed optimizer
settings, epoch $i$ produces $x_{i}=f\left(x_{i-1}\right)$. Although
$x_{i}$ becomes the input to the next epoch, the client can recompute
and verify the correctness of the computing in epoch $i$ from the
original parameter $x_{i-1}$ and the output $x_{i}$. 

\subsection{Threat Model}\label{subsec:Threat-Model}

Note that a worker may reduce cost or increase revenue by allocating
less computation than promised or by fabricating results. It may execute
only a fraction of sub-tasks and return inaccurate outputs to cut
energy and time, or it may shrink per-sub-task resources in order
to accept more tasks. We summarize several typical misbehavior below. 
\begin{itemize}
\item \textbf{Lazy workers (dishonesty).} A lazy worker fabricates or skips
part of the computation while still reporting full completion.
\item \textbf{Data-poisoning attackers (maliciousness).} An attacker intentionally
messes with the inputs or intermediate states such that the final
output becomes biased or incorrect.\textbf{}
\end{itemize}
Partial execution reduces validity and usability, degrades QoS with
higher latency and failure risk, and undermines trust. We define the
\emph{adversarial rate} $\beta$ as the probability that a worker
returns an incorrect result for a sub-task. It reflects the worker's
tendency to misbehave during task execution, which may be due to dishonesty
or maliciousness. Given $\beta$, the number of incorrect results
among $m$ sub-tasks is expected to be $m\beta$. For trustworthy
distributed computing, we have to guarantee that every worker performs
their workload honestly and outputs the corresponding results.

\section{Trustworthy Distributed Computing}

\subsection{Overview}

To address the above challenge, we propose a blockchain-enabled
trustworthy distributed computing framework via sampling and verification.
Briefly, a client decomposes a task into multiple sub-tasks and assigns
them to a pool of workers via an on-chain smart contract. Participating
workers must place a token escrow on-chain that is forfeitable if
misbehavior is detected. Then, every worker executes their sub-tasks
by computing $y_{i}=f\left(x_{i}\right)$. These outputs $y_{i}$
are organized as the leaves of a Merkle tree, of which the root is
committed to the blockchain before a prescribed deadline. (See Section
\ref{subsec:Merkle-Tree} for details on the Merkle tree.) To ensure
the result's integrity, the client randomly samples several sub-tasks
and verifies the outputs via the verification function $v\left(y_{i},x_{i};f\right)$.
A worker will receive the payment if all its sampled sub-tasks pass
the verification; otherwise, the worker's escrow is forfeited. 

Consider a worker assigned $m$ sub-tasks by the client. Among these
$m$ sub-tasks, the client randomly samples $m_{s}$ sub-tasks for
verification. The rental payment from the client is $\pi$ per sub-task
such that the total rental for this worker is $m\pi$, and the cost
of computing one sub-task is $c$ for both the client and the worker.
If a client receives a correct output of a sub-task, the utility the
client gains is denoted as $g$. A participating worker is required
to deposit a certain amount of tokens on-chain, denoted by $r$. For
convenience, all symbols used in our framework are summarized in Table
\ref{tab:notation}.
\begin{figure*}[t]
\centering \includegraphics[width=0.89\textwidth]{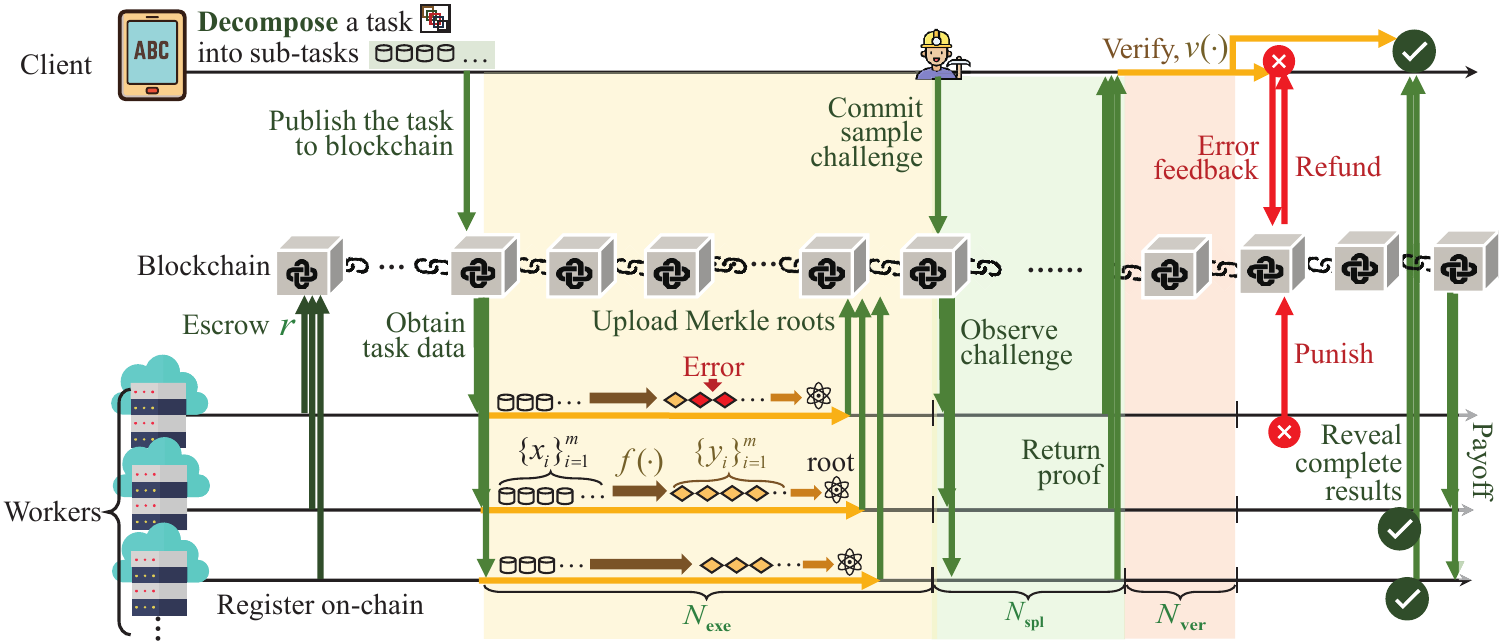}
\caption{Workflow of blockchain-enabled trustworthy distributed computing framework.}
\label{fig:workflow}\vspace{-1.5em}
\end{figure*}
\begin{table}[t]
\centering
\caption{Symbol definitions.}
\label{tab:notation} \centering\renewcommand{\arraystretch}{1.05}\begin{raggedright}%
\begin{tabular}{|c|c|}
\hline 
Symbols & Explanations\tabularnewline
\hline 
\hline 
$m$ & Number of sub-tasks in the delegated task\tabularnewline
\hline 
$\pi$ & Rental price per sub-task paid by client\tabularnewline
\hline 
$c$ & Local computation cost per sub-task\tabularnewline
\hline 
$\omega$ & Sampling ratio of the client\tabularnewline
\hline 
$r$ & Worker's on-chain deposit\tabularnewline
\hline 
$\beta\in\left[0,1\right]$ & Worker's adversarial rate per sub-task\tabularnewline
\hline 
$g$ & Client's per-sub-task utility when correct\tabularnewline
\hline 
$u_{w}$ & Worker's revenue\tabularnewline
\hline 
$u_{c}$ & Client's revenue\tabularnewline
\hline 
\end{tabular}\end{raggedright}\vspace{-1em}
\end{table}

\subsection{Detailed Workflow}

Fig. \ref{fig:workflow} shows how the framework works in practice.
More specifically, the trustworthy computing undergoes six stages:
\begin{enumerate}
\item \textbf{Task Request.} The client publishes a delegation request for
a decomposable task on the blockchain with the decomposed sub-tasks
associated with several deadlines to avoid no-response situations.
The published sub-tasks are then distributed, by the blockchain smart
contracts, across a pool of workers. Next, we consider a worker who
receives $m$ sub-tasks from the client. Accordingly, the client escrows
the rental $m\pi$ on the blockchain for this worker, who registers
on-chain with a deposit $r$.
\item \textbf{Task Execution.} The worker performs $y_{i}=f\left(x_{i}\right)$
on each sub-task $i$ it receives from the blockchain. Afterward,
it generates a Merkle tree in which each leaf node, $h_{i}$, is a
hash evaluation of the sub-task $i$. The worker then publishes on
the blockchain only the $\mathsf{root}$ of the Merkle tree, as a
short commitment to its processed sub-tasks for integrity and authenticity.
The full data and outputs do not have to be uploaded but can be stored
off-chain. The task execution must be finished within $N_{\text{exe}}$
blocks after the block including the task request.
\item \textbf{Sampling Challenge (client).} The client randomly samples
$m_{s}$ sub-tasks and commits their indices on the blockchain, specifying
the sub-tasks to be verified. 
\item \textbf{Sample Execution (worker).} After receiving the sampled sub-tasks,
the worker returns $x_{i}$ and $y_{i}$ of the sampled sub-tasks
together with the corresponding Merkle authentication paths to the
client. For example, for the sub-task $i$, the worker should send
the sibling hash values along the path from the leaf $h_{i}$ to the
Merkle $\mathsf{root}$. (The details are presented in Section \ref{subsec:Merkle-Tree}.)
The above process should be finished within $N_{\text{spl}}$ blocks.
\item \textbf{Client-Side Verification.} The client recomputes the sampled
sub-tasks locally using $v\left(\cdot\right)$ and compares the result
against the output from the worker. It also verifies, using the provided
Merkle authentication path, that the output is consistent with the
previously committed $\mathsf{root}$. If any mismatch appears, the
client uploads the indices of the erroneous sub-tasks to the blockchain.
Otherwise, the client confirms the sample is correct. The verification
results must be uploaded within $N_{\text{ver}}$ blocks.
\item \textbf{Settlement.} If verification passes, the worker returns the
complete results, i.e., $y_{i}$, for all $m$ sub-tasks to the client.
The smart contract then releases the rental payment to the worker.
Otherwise, the worker who fails to pass the verification has its escrowed
deposit automatically deducted on-chain as compensation for the client,
and the rental fee paid by the client is also refunded.
\end{enumerate}

\subsection{Commit via Merkle Tree}\label{subsec:Merkle-Tree}

To provide compact commitments and enable efficient verification,
each worker uses a Merkle tree to commit to all the sub-task results.
A Merkle tree is a binary hash tree that summarizes a large set of
data items in a single short digest. At the bottom, each leaf node
stores a fixed-length hash of one data item, and internal nodes store
hashes of their two children. After completing the sub-tasks assigned
to it and obtaining outputs $y_{i}$ for inputs $x_{i}$, the worker
first generates a leaf value for each sub-task, such as
\begin{equation}
h_{i}=\mathrm{Hash}\left(y_{i}\right),\label{eq:leaf_hash}
\end{equation}
where $\mathrm{Hash}(\cdot)$ is a collision-resistant hash function.
(When the input data are part of the committed task, the worker instead
sets $h_{i}=\mathrm{Hash}\left(x_{i}||y_{i}\right)$ where $||$ denotes
concatenation.) These leaf hashes $h_{i}$ are arranged as the leaves
of a binary tree, and for each tree node, the worker computes its
value as the hash of the ordered combination of its two children.
This bottom-up hashing continues until the worker obtains the Merkle
$\mathsf{root}$, which is then posted on the blockchain as a commitment.
\begin{figure}[t]
\centering \includegraphics[width=0.44\textwidth]{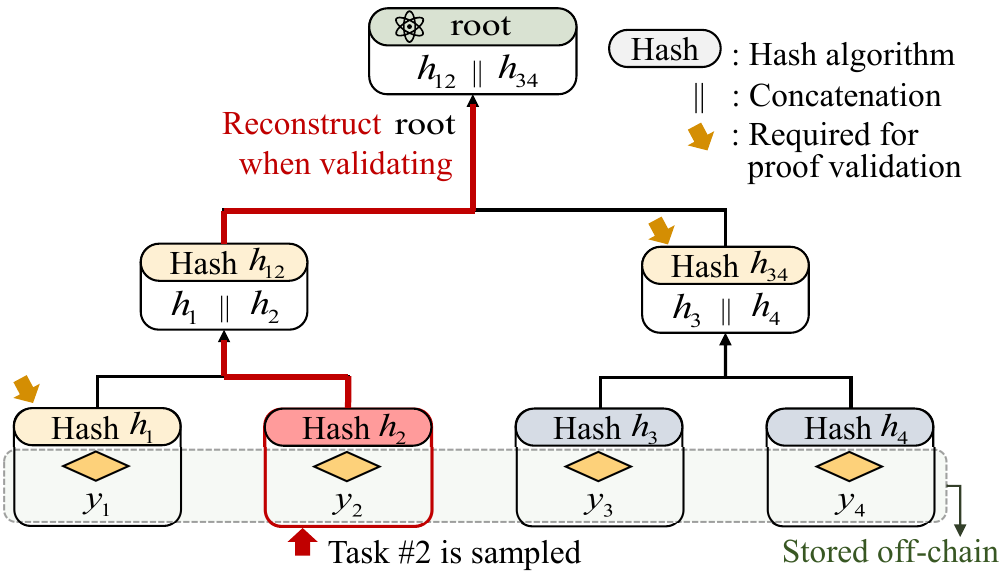}\caption{Merkle proof for four sub-tasks sampled by the client.}
\label{fig:merkle_verify}\vspace{-1.5em}
\end{figure}

Now we show why a Merkle tree yields a compact opening proof for
a sampled sub-task and therefore reduces verification overhead. For
a sampled sub-task $i$, the worker returns $y_{i}$ together with
the Merkle path from the leaf hash $h_{i}$ to $\mathsf{root}$. The
client first obtains $h_{i}$ using \eqref{eq:leaf_hash}, then reconstructs
its ancestor hashes by combining $h_{i}$ with the provided sibling
hashes, e.g., $h_{12}=\mathrm{Hash}\left(h_{1}||h_{2}\right)$ in
Fig. \ref{fig:merkle_verify}, until it reaches $\mathsf{root}$,
which it compares with the one committed on-chain previously. This
check requires only a logarithmic-size proof for the sampled result,
with a verification path of length $O\left(\log m\right)$. The Merkle
tree can guarantee verification efficiency and keep the on-chain proof
size compact.

The Merkle tree $\mathsf{root}$ can effectively prevent dishonest
workers from recomputing sub-tasks after they receive the sample challenges.
The worker commits $\mathsf{root}$ on-chain once it completes its
assigned sub-tasks, which fixes all hashes in the Merkle tree. Thus,
the returned $y_{i}$ and the verification path must recompute to
the same committed $\mathsf{root}$. Any last-minute change of $y_{i}$
changes $h_{i}$ and propagates to a different $\mathsf{root}$, and
such a mismatch can be easily detected unless the worker can break
the collision resistance of $\mathrm{Hash}\left(\cdot\right)$.

\section{Game Modeling}\label{sec:game}

\subsection{Sampled Verification}

We formalize the interaction between a client and a worker as a Stackelberg
game. In verification, the client randomly selects $m_{s}$ sub-tasks.
Let $E$ be the number of incorrect results found during the verification.
Recall the threat model where the worker may cheat with the same probability
$\beta$ for every sub-task, so $E$ follows a binomial distribution
$E\sim\mathcal{B}\left(m_{s},\beta\right)$. The probability of no
incorrect result is
\begin{equation}
\Pr\left(E=0\right)=\left(1-\beta\right)^{m_{s}}.\label{eq:no_error_found}
\end{equation}
The \emph{detection probability} of at least one incorrect result
is
\begin{equation}
\Pr\left(E\ge1\right)=1-\Pr\left(E=0\right)=1-\left(1-\beta\right)^{m_{s}},\label{eq:at_least_one_error}
\end{equation}
which increases with the sample size $m_{s}$ and the adversarial
rate $\beta$ monotonically. For small $\beta$, we have $1-\left(1-\beta\right)^{m_{s}}\approx1-e^{-m_{s}\beta}$.
In this case, the detection probability is governed by the product
$m_{s}\beta$, i.e., the expected number of erroneous sub-tasks in
the sampled set. A small sample size can still give a non-negligible
detection probability when $\beta$ is large. 

\subsection{Stackelberg Game}

Given the adversarial rate $\beta$, we can derive the payoffs
for both the client and the worker by modeling their interaction as
a Stackelberg game. As the leader, the client chooses the strategy
$\left(\omega,r\right)$ while anticipating the worker's response,
where $\omega\triangleq m_{s}/m$ represents the \emph{sampling ratio}.
For a given adversarial rate $\beta$, the client gains a benefit
$g\left(1-\beta\right)m$ from correct results, where $g$ is the
benefit per sub-task and $g>\pi$. If the verification detects at
least one erroneous sub-task, the client also obtains the worker's
deposit $r$. The probability of this event is $\Pr\left(E\ge1\right)$,
given in \eqref{eq:at_least_one_error}. For the cost, the client
pays the rental $\pi m$ to the worker if the worker passes verification,
which occurs with probability $\left(1-\beta\right)^{m\omega}$. The
client verifies the sampled tasks by recomputing and thus the verification
cost is $\omega mc$. Hence, in the first stage of the game, the client
maximizes its revenue $u_{c}$ by
\begin{align}
\underset{\omega,r}{\text{maximize}} & \quad u_{c}=g\left(1-\beta\right)m+r\left(1-\left(1-\beta\right)^{m\omega}\right)\nonumber \\
 & \quad\quad\quad\quad\quad-\pi m\left(1-\beta\right)^{m\omega}-\omega mc\label{eq:stage_2_problem}\\
\text{subject to} & \quad0\le\omega\le1,\ r\geq0.\nonumber 
\end{align}
Note that the number of sampled tasks $m_{s}=\omega m$ must be an
integer between 0 and $m$, which also limits the value of $\omega$
to be several discrete values. However, in our game formulation, we
extend the definition of the client's utility $u_{c}$ to the interval
$[0,1]$ and relax $\omega$ to be a continuous real-valued variable.
The following worker's revenue $u_{w}$ is extended in the same manner.
The continuous extension will not alter the game formulation or affect
the resulting conclusions. After observing $\omega$ and $r$, the
worker acts as the follower and chooses the adversarial rate $\beta$.
The worker incurs a computation cost of $c$ for each correctly computed
sub-task, and the total computation cost is $cm\left(1-\beta\right)$.
If the worker fails verification, it loses the deposit $r$ to the
client. Otherwise, it receives the rental $\pi m$, which occurs with
probability $\Pr\left(E=0\right)$, as given in \eqref{eq:no_error_found}.
Therefore, following the client, the worker maximizes its revenue
$u_{w}$ in stage 2:
\begin{align}
\underset{\beta}{\text{maximize}} & \quad u_{w}=\pi m\left(1-\beta\right)^{m\omega}-r\left(1-\left(1-\beta\right)^{m\omega}\right)\nonumber \\
 & \quad\quad\quad\quad\quad-cm\left(1-\beta\right)\label{eq:stage_1_problem}\\
\text{subject to} & \quad0\le\beta\le1.\nonumber 
\end{align}
This game captures the sequential interaction between the client
and the worker. As the leader, the client first sets the sampling
ratio $\omega$ and deposit $r$, after which the worker chooses its
best response $\beta$ to maximize revenue. It reveals an interesting
trade-off: the worker balances saved computation cost against the
risk of detection and deposit loss. A larger $\beta$ reduces computation
cost but raises the probability of being penalized. The client balances
verification overhead against compensation from detected misbehavior.
A larger $\omega$ improves detection but increases verification cost.
Thus, stronger verification or a larger deposit can deter misbehavior,
but the client must balance this deterrence against verification and
on-chain overhead.

\section{Nash Equilibrium Analysis}\label{sec:bestresponse}

\subsection{Worker's Best Response}\label{subsec:WorkerBestResponse}

To solve the Stackelberg game defined in Section \ref{sec:game},
we proceed by backward induction. Given the sampling ratio $\omega$
and required deposit $r$ chosen by the client, the worker selects
its adversarial rate $\beta$ to maximize its payoff. The rational
worker will trade off saved cost at high $\beta$ against a higher
chance of being caught. Solving \eqref{eq:stage_1_problem} yields
the optimal adversarial rate $\beta^{\star}$ under given $\omega$
and $r$. 
\begin{thm}
\label{thm:worker} Given sampling ratio $\omega$ and deposit $r$,
the worker's optimal adversarial rate $\beta^{\star}$ is given by
\begin{equation}
\beta^{\star}=\begin{cases}
0, & \omega\ge\frac{1}{m},\ r>-\left(\pi-c\right)m,\\[4pt]
 & \text{ or }0<\omega<\frac{1}{m},\ r\ge-\pi m+\frac{c}{\omega},\\
\beta_{0}, & 0<\omega<\frac{1}{m},\ r<-\pi m+\frac{c}{\omega},\\[4pt]
1, & \omega\ge\frac{1}{m},\ r<-\left(\pi-c\right)m,
\end{cases}\label{eq:worker_optimal_epsilon}
\end{equation}
where 
\begin{equation}
{\displaystyle \beta_{0}=1-\left(\frac{c}{\left(\pi m+r\right)\omega}\right)^{\frac{1}{m\omega-1}}}.
\end{equation}
For the boundary case where $\omega>1/m$ and $r=-\left(\pi-c\right)m$,
$\beta^{\star}$ could be either 0 or 1; for $\omega=1/m$ and $r=-\left(\pi-c\right)m$,
any $\beta^{\star}\in\left[0,1\right]$ is optimal. 
\end{thm}
\begin{proof}
The first derivative of the worker's objective in \eqref{eq:stage_1_problem}
is 
\begin{equation}
\frac{\partial u_{w}}{\partial\beta}=-\left(\pi m+r\right)m\omega\left(1-\beta\right)^{m\omega-1}+cm.
\end{equation}
Its second derivative is 
\begin{equation}
\frac{\partial^{2}u_{w}}{\partial\beta^{2}}=\left(\pi m+r\right)m\omega\left(m\omega-1\right)\left(1-\beta\right)^{m\omega-2}.
\end{equation}
Since $\left(\pi m+r\right)m\omega>0$ and $\left(1-\beta\right)^{m\omega-2}>0$,
the convexity of $u_{w}$ depends on the value of $m\omega-1$.

\begin{figure}[t]
\centering \includegraphics[width=0.95\linewidth]{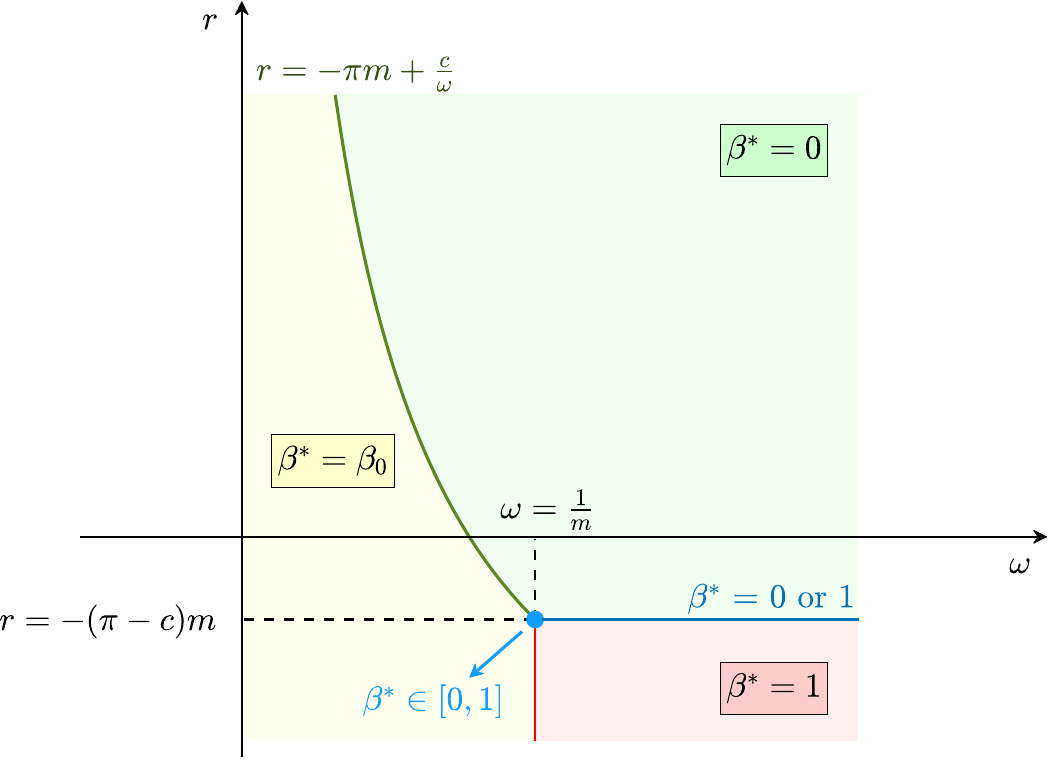} \caption{Regions of worker's optimal adversarial rate $\beta^{\star}$.}
\label{fig:4} \vspace{-1em}
\end{figure}
\emph{Case 1:} $\omega>1/m$. $u_{w}$ is convex in $\beta$, so the
maximum lies at the boundary: 
\begin{align}
u_{w}|_{\beta=0} & =\pi m-cm,\\
u_{w}|_{\beta=1} & =-r.
\end{align}
If $u_{w}|_{\beta=0}>u_{w}|_{\beta=1}$, then $\beta^{\star}=0$;
otherwise $\beta^{\star}=1$. This gives 
\begin{equation}
\beta^{\star}=\begin{cases}
1, & r\le-\left(\pi-c\right)m,\\
0, & r\geq-\left(\pi-c\right)m.
\end{cases}
\end{equation}

\emph{Case 2:} $\omega=1/m$. $\tfrac{\partial^{2}u_{w}}{\partial\beta^{2}}=0$
yields a linear revenue with the slope $\tfrac{\partial u_{w}}{\partial\beta}=cm-\pi m-r$.
Hence 
\begin{equation}
\beta^{\star}=\begin{cases}
1, & r<-\left(\pi-c\right)m,\\
\forall\beta\in\left[0,1\right], & r=-\left(\pi-c\right)m,\\
0, & r>-\left(\pi-c\right)m.
\end{cases}
\end{equation}

\emph{Case 3:} $0<\omega<1/m$. $u_{w}$ is concave in $\beta$. Setting
$\tfrac{\partial u_{w}}{\partial\beta}=0$ gives the stationary point:
\begin{equation}
\beta_{0}=1-\left(\frac{c}{\left(\pi m+r\right)\omega}\right)^{\frac{1}{m\omega-1}}.\label{eq:beta_0}
\end{equation}
Given that $\tfrac{c}{\left(\pi m+r\right)\omega}>0$, we have $\beta_{0}<1$.
Enforcing $0\le\beta\le1$ yields 
\begin{equation}
\beta^{\star}=\begin{cases}
0, & r\ge-\pi m+\frac{c}{\omega},\\
\beta_{0}, & r<-\pi m+\frac{c}{\omega}.
\end{cases}
\end{equation}
Combining the three cases yields \eqref{eq:worker_optimal_epsilon}. 
\end{proof}
Theorem \ref{thm:worker} shows the worker's best response $\beta^{\star}$
under given $r$ and $\omega$. If $r>-\left(\pi-c\right)m$, a larger
deposit $r$ or sampling ratio $\omega$ decreases the worker's expected
payoff due to the verification. Intuitively, this pushes the worker
to adopt more honest behavior. There is a threshold value of $\omega$
where the worker's best response becomes fully trustworthy, i.e.,
$\beta^{\star}=0$, once $\omega$ exceeds that threshold. On the
other hand, if $r\le-\left(\pi-c\right)m$, fully trustworthy computing
can never be the worker's best response for any $\omega$. These regions
are illustrated in Fig. \ref{fig:4}.

From Theorem \ref{thm:worker}, if 
\begin{equation}
\omega\ge\frac{1}{m}\quad\text{and}\quad r>-\left(\pi-c\right)m,
\end{equation}
or if 
\begin{equation}
0<\omega<\frac{1}{m}\quad\text{and}\quad r\ge-\pi m+\frac{c}{\omega},\label{eq:uw_maxpoint}
\end{equation}
then $u_{w}$ is maximized at $\beta^{\star}=0$, so the worker prefers
trustworthy computation. Fig. \ref{fig:4} visualizes how the minimum
required $r$ grows as $\omega$ decreases under different $\beta$.
The green area marked by $\beta^{\star}=0$ corresponds to trustworthy
computation, while the nonzero-$\ensuremath{\beta^{\star}}$ area
indicates parameter choices where the worker has an incentive to cheat.
The deterrence effect of sampling is not uniform across $\omega$.
In the low-sampling regime, i.e., $0<\omega<1/m$, the trust boundary
is the curve $r=-\pi m+c/\omega$. Its steep shape near small $\omega$
indicates a strong substitution between sampling and escrow. Here,
a small increase in $\omega$ can sharply reduce the deposit required
to deter misbehavior. Fig. \ref{fig:4} also reveals a transition
at the point $\omega=1/m$. Once $\omega\ge1/m$, the deposit threshold
no longer decreases. In this case, a larger $\omega$ can still raise
the detection probability for trustworthy computing, but it also increases
the client's verification overhead.
\begin{figure*}[t]
\centering
\begin{equation}
\tag{25}\begin{aligned}\frac{\partial u_{c}\left(\omega\right)}{\partial\omega} & =gm\left(\frac{c}{\left(\pi m+r\right)\omega}\right)^{\frac{1}{m\omega-1}}\left(-\frac{m}{\left(m\omega-1\right)^{2}}\ln\frac{c}{\left(\pi m+r\right)\omega}-\frac{1}{\left(m\omega-1\right)\omega}\right)-cm\\
 & \quad\quad\quad-\left(\pi m+r\right)\left(\frac{c}{\left(\pi m+r\right)\omega}\right)^{\frac{m\omega}{m\omega-1}}\left(-\frac{m}{\left(m\omega-1\right)^{2}}\ln\frac{c}{\left(\pi m+r\right)\omega}-\frac{m}{m\omega-1}\right).
\end{aligned}
\label{eq:deriv_revenue_client}
\end{equation}
\begin{equation}
\tag{26}G\left(\omega\right)=\frac{c\left(1-m\omega-\ln\left(\frac{c}{\left(\pi m+r\right)\omega}\right)+\left(1-m\omega\right)^{2}\omega\left(\frac{c}{\left(\pi m+r\right)\omega}\right)^{\frac{1}{1-m\omega}}\right)}{1-m\omega-m\omega\ln\left(\frac{c}{\left(\pi m+r\right)\omega}\right)}.\label{eq:trancedental_eq}
\end{equation}

\rule[0.5ex]{1\textwidth}{0.5pt}

\vspace{-1em}
\end{figure*}

\subsection{Optimal Sampling Strategy}\label{subsec:Optimal-Sampling-Strategy}

A client can select $\omega$ to obtain trustworthy service, i.e.,
to guarantee that the worker computes with $\beta=0$. Given $r>-\left(\pi-c\right)m$,
we establish a sufficient condition under which the client's payoff
$u_{c}\left(\omega\right)$ is strictly increasing. 
\begin{lem}
\label{lem:client-monotonicity}Let $\rho=\pi/c$ denote the payment-to-cost
ratio, and define $H\left(\rho\right)\triangleq\sup_{a\geq\rho,\,0<x<1}\Phi\left(a,x\right)$,
where
\begin{equation}
\Phi\left(a,x\right)=\frac{1-\frac{x}{a}-\ln\frac{1}{x}+\left(1-\frac{x}{a}\right)^{2}\frac{x}{a}x^{-\frac{1}{1-x/a}}}{1-\frac{x}{a}-\frac{x}{a}\ln\frac{1}{x}}.\label{eq:phi_a_x}
\end{equation}
Denote $\rho_{0}$ be the root of $H\left(\rho\right)=\rho$. If $r>-\left(\pi-c\right)m$
and $\rho\ge\rho_{0}$, we have
\begin{equation}
\frac{\partial u_{c}\left(\omega\right)}{\partial\omega}>0,\qquad\forall\,\omega\in\left(0,\frac{c}{r+\pi m}\right).
\end{equation}
\end{lem}
\begin{proof}
By Theorem \ref{thm:worker}, when $r>-\left(\pi-c\right)m$, we have
\begin{equation}
u_{c}\left(\omega\right)=\begin{cases}
g\left(1-\beta_{0}\left(\omega\right)\right)m+r\left(1-\left(1-\beta_{0}\left(\omega\right)\right)^{m\omega}\right)\\
\quad-\pi m\left(1-\beta_{0}\left(\omega\right)\right)^{m\omega}-\omega mc,\quad0<\omega<\tfrac{c}{r+\pi m},\\[2pt]
gm-\pi m-\omega mc,\quad\omega\ge\tfrac{c}{r+\pi m},
\end{cases}
\end{equation}
where ${\displaystyle \beta_{0}\left(\omega\right)}$ is given in
\eqref{eq:beta_0}. As the worker uses its best response $\beta_{0}$,
the client's payoff becomes
\begin{equation}
\begin{aligned}u_{c}\left(\omega\right)= & gm\left(\frac{c}{\left(\pi m+r\right)\omega}\right)^{\frac{1}{m\omega-1}}+r-\omega mc\\
 & \ \ \ \ -\left(r+\pi m\right)\left(\frac{c}{\left(\pi m+r\right)\omega}\right)^{\frac{m\omega}{m\omega-1}}.
\end{aligned}
\end{equation}
By differentiating the client's payoff with respect to $\omega$ and
rearranging the result, we can show that $\partial u_{c}\left(\omega\right)/\partial\omega>0$
is equivalent to $g>G\left(\omega\right)$. $\partial u_{c}\left(\omega\right)/\partial\omega$
and $G\left(\omega\right)$ are given in \eqref{eq:deriv_revenue_client}
and \eqref{eq:trancedental_eq} respectively. \setcounter{equation}{26}
Now we show that the payment-to-cost ratio $\rho>\rho_{0}$ guarantee
$g>G\left(\omega\right)$. Since $g>\pi=c\rho$, it is sufficient
to ensure that $G\left(\omega\right)\leq c\rho$. For $a>1$ and $0<x<1$,
define $\Phi\left(a,x\right)$ in \eqref{eq:phi_a_x} where we set
$x=\left(r+\pi m\right)\omega/c$ and $a=\left(r+\pi m\right)/\left(cm\right)$.
From $0<\omega<c/\left(r+\pi m\right)$, we have $0<x<1$, $a=\pi/c+r/\left(cm\right)\geq\rho$,
and $x/a=m\omega$. Substituting these variables into \eqref{eq:trancedental_eq}
gives 
\begin{equation}
\frac{G\left(\omega\right)}{c}=\frac{1-\dfrac{x}{a}-\ln\dfrac{1}{x}+\left(1-\dfrac{x}{a}\right)^{2}\dfrac{x}{am}x^{-\frac{1}{1-x/a}}}{1-\dfrac{x}{a}-\dfrac{x}{a}\ln\dfrac{1}{x}},\label{eq:G_Phi_bound}
\end{equation}
and $G\left(\omega\right)/c\leq\Phi\left(a,x\right)$ due to $m\geq1$
and the positivity of the common denominator. 

To guarantee the target condition $G\left(\omega\right)\leq c\rho$,
define the worst-case bound as $H\left(\rho\right)\triangleq\sup_{a\geq\rho,\,0<x<1}\Phi\left(a,x\right)$.
We seek the smallest threshold $\rho_{0}$ such that $H\left(\rho\right)\leq\rho$
for every $\rho\geq\rho_{0}$. Since the feasible region of $H\left(\rho\right)$
shrinks as $\rho$ increases, $H\left(\rho\right)$ is non-increasing.
For any $\rho\geq\rho_{0}$, the monotonicity of $H\left(\rho\right)$
gives 
\begin{equation}
\frac{G\left(\omega\right)}{c}\leq\Phi\left(a,x\right)\leq H\left(\rho\right)\leq H\left(\rho_{0}\right)\leq\rho_{0}\leq\rho=\frac{\pi}{c}.\label{eq:lemma_final_bound}
\end{equation}
Hence, $G\left(\omega\right)<\pi<g$. Therefore, $\partial u_{c}\left(\omega\right)/\partial\omega>0$
for all $0<\omega<c/\left(r+\pi m\right)$. This completes the proof.
\end{proof}
Lemma \ref{lem:client-monotonicity} establishes that, under the condition
of $\pi/c\ge\rho_{0}$, the client's utility increases throughout
the low-sampling region $0<\omega<c/\left(r+\pi m\right)$. In practice,
$\rho_{0}$ might be difficult to obtain, since solving $\rho_{0}$
for the boundary equation $H\left(\rho_{0}\right)=\rho_{0}$ along
with the extremest condition $\Phi\left(a,x\right)$ forms a transcendental
system. We hence obtain it's numerical solution as rounded upward
to $\rho_{0}\approx$1.3115. At $\omega=c/\left(r+\pi m\right)$,
the worker's best response switches to trustworthy computation. Beyond
this boundary, correctness is already ensured such that additional
sampling only increases the client's verification cost. This transition
determines the client's optimal sampling strategy, as we formalize
in the following theorem.
\begin{thm}
\label{thm:client}Given $r>-\left(\pi-c\right)m$ and $\pi/c\ge\rho_{0}$
satisfying Lemma \ref{lem:client-monotonicity}, the client's optimal
sampling ratio is
\begin{equation}
\omega^{\star}=\frac{c}{r+\pi m}.\label{eq:client_optimal_omega}
\end{equation}
\end{thm}
\begin{proof}
By Lemma \ref{lem:client-monotonicity}, $u_{c}$ is strictly increasing
with $\omega$ on $0<\omega<c/\left(r+\pi m\right)$. For $\omega\ge c/\left(r+\pi m\right)$,
\begin{equation}
u_{c}=gm-\pi m-\omega mc,
\end{equation}
and we have $\tfrac{\partial u_{c}}{\partial\omega}=-mc<0$. Hence
the maximum occurs at $\omega=c/\left(r+\pi m\right)$ with
\begin{equation}
u_{c}\big|_{\omega=\frac{c}{r+\pi m}}=gm-\pi m-\frac{mc^{2}}{r+\pi m},
\end{equation}
which proves that \eqref{eq:client_optimal_omega} is the unique optimum
and completes the proof.
\end{proof}
Theorem \ref{thm:client} provides a rule for choosing the sampling
ratio $\omega$ under the conditions $r>-\left(\pi-c\right)m$ and
$\pi/c\ge\rho_{0}$. The last sufficient condition is required only
for the monotonicity argument in Lemma \ref{lem:client-monotonicity}.
Once the deposit $r$ and price $\pi$ are fixed, for $\omega<\omega^{\star}$,
extra samples increase both the chance of catching errors and the
expected deposit refund, whereas for $\omega>\omega^{\star}$, more
samples add verification cost and reduce the client's profit. From
\eqref{eq:client_optimal_omega}, we can see that larger $r$ or $\pi$
permit a smaller sampling ratio $\omega^{\star}$, and the verification
cost averaged over each sub-task vanishes as $m$ increases.

\subsection{One Test is Enough}\label{subsec:comm}

Following Theorem \ref{thm:client}, we highlight the minimal-interaction
setting enabled by the economic analysis.
\begin{thm}
\label{thm:onetest}For a decomposable task with $m$ sub-tasks, if
the client samples exactly one sub-task, i.e., $\omega=1/m$, and
sets deposit $r\ge m\left(c-\pi\right)$, then the worker's revenue
$u_{w}$ is maximized at $\beta^{\star}=0$. The one-test verification
is sufficient to guarantee trustworthy computing for a rational worker.
\end{thm}
\begin{figure}[t]
\centering \includegraphics[width=0.46\textwidth]{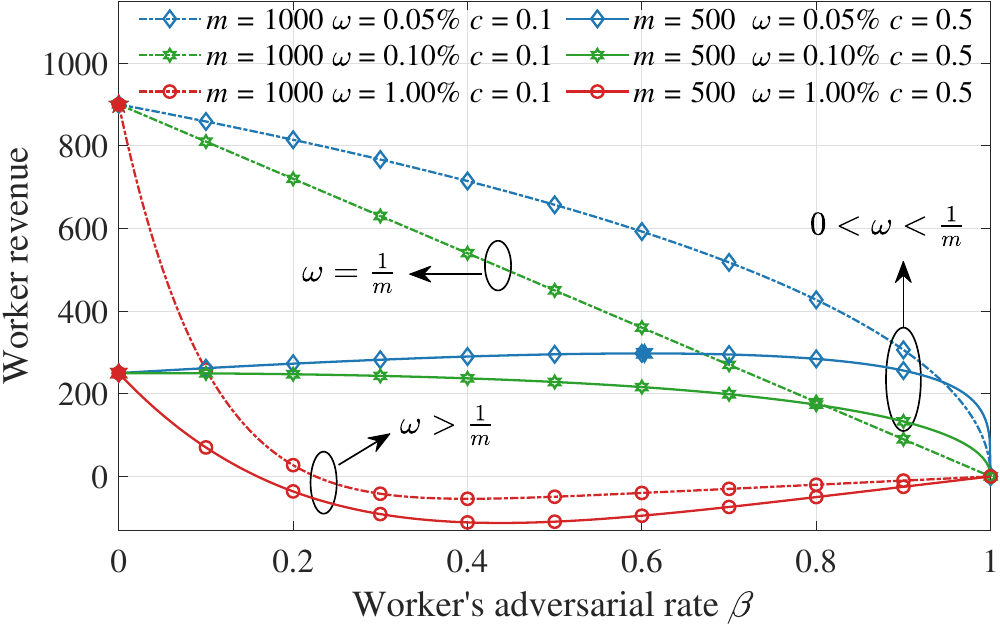} \caption{Impact of worker's adversarial rate on revenue under different sampling
ratios and parameters.}
\label{fig:5}

\vspace{-0.4em}
\end{figure}
From Theorem \ref{thm:client}, we have $\omega^{\star}<1/m$, which
means that the optimal sampling ratio corresponds to fewer than one
sampled sub-task. In practice, the client can sample one sub-task
among the $m$ sub-tasks for local verification and still ensure correct
results. This leads to Theorem \ref{thm:onetest}. Specifically, Theorem
\ref{thm:onetest} considers the boundary condition derived in Section
\ref{subsec:Optimal-Sampling-Strategy}: when $\omega\ge1/m$ and
$r\ge-\pi m+c/\omega$, the worker's best response is $\beta^{\star}=0$.
Setting $\omega=1/m$ yields the one-test verification rule. $r\ge m\left(c-\pi\right)$
has a simple economic interpretation. On the one hand, a dishonest
worker can save the computation cost $cm$ by skipping all computations,
but risks losing the deposit $r$ if detected. This potential loss
outweighs the benefit of misbehavior, so any deviation lowers the
worker's expected payoff. On the other hand, an honest worker earns
non-negative revenue when $\pi\ge c$. Thus, one-test verification
balances low verification cost with strong incentives for trustworthy
computation through a single deposit.

In practice, the client recomputes only one sampled sub-task. With
the Merkle commitment introduced in Section \ref{subsec:Merkle-Tree},
the client needs only a compact proof for that sampled sub-task, while
all unsampled results remain off-chain and the blockchain stores only
the commitment root and settlement record. Thus, the one-test verification
rule reduces verification-related communication and on-chain storage.
The rule also provides a scalable verification scheme. Its trustworthiness
condition is independent of the client's per-sub-task profit $g$,
which is often difficult to estimate. Instead, $c$ and $\pi$ determine
the required deposit $r$, while the number of sampled sub-tasks can
be fixed to $1$. As $m$ increases, the client continues to verify
only one sub-task and adjusts the deposit according to observable
pricing and cost parameters. Therefore, the verification workload
does not grow with $m$, which enables trustworthy verification for
large-scale workloads.

\section{Experimental Results}

We conduct a number of experiments to evaluate how key system parameters
affect the performance of our proposed trustworthy computing framework.
Unless stated otherwise, we consider a single client that delegates
a decomposable task with $m=1000$ homogeneous sub-tasks and adopt
the default parameter set $\omega=0.01$, $\pi=1$, $r=10$, $c=0.1$,
and $g=1.1$.
\begin{figure}[t]
\centering \includegraphics[width=0.485\textwidth]{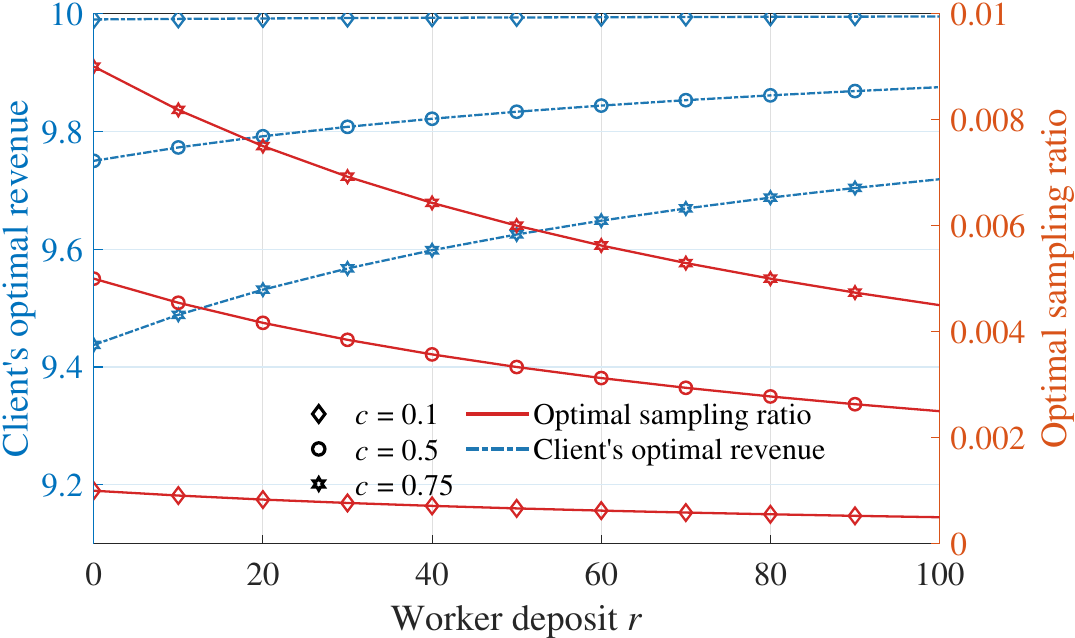} \caption{Impact of the worker's deposit on the client's optimal sampling ratio
and optimal revenue.}
\label{fig:6}\vspace{-0.8em}
\end{figure}

Fig. \ref{fig:5} shows how the worker's revenue $u_{w}$ changes
with the adversarial rate $\beta$ under different sampling ratios.
For the same deposit $r$ and cost $c$, when $0<\omega<1/m$, the
revenue curve may reach its peak at a positive $\beta$ instead of
at $\beta=0$. This means that if the sampling ratio is too low, a
misbehaving worker can sometimes earn more by providing incorrect
results. This demonstrates that a very low sampling ratio may not
necessarily create strong incentives for producing correct results.
On the other hand, choosing $\omega\ge1/m$ makes it more difficult
for the worker to gain from misbehavior and tends to make the worker's
best response align with correct computation. The figure also shows
scenarios with different $c$. A higher $c$ lowers the worker's revenue
for any $\beta$ since the cost of executing the delegated computation
increases. Additionally, with fixed $m$ and $c$, different sampling
ratios result in varying verification costs for the client. Therefore,
in practice, the client should choose $\omega$ by balancing the verification
costs with the incentives for workers to produce correct results.

Then, we examine how the worker's deposit $r$ affects the client's
optimal sampling ratio and revenue, as shown in Fig. \ref{fig:6}.
For each deposit $r$, one can find the sampling ratio that maximizes
the client's expected utility. When $r$ increases, the client's optimal
sampling ratio $\omega$ decreases and the optimal revenue increases.
A larger deposit raises the penalty for detected misbehavior, and
therefore the client can rely less on sampling to ensure trustworthy
computation and reduce verification costs. The figure also shows the
effect of the local computation cost $c$. As $c$ increases, the
client's optimal sampling ratio goes up. A higher cost means the worker's
computation is more expensive and misbehavior becomes more attractive,
such that the client needs to sample more to maintain the same level
of trust. However, a higher $c$ also makes each sampled verification
more expensive, and the client's optimal revenue decreases. These
results illustrate the trade-off between the deposit amount and the
sampling intensity, and show how adjusting $r$ allows the client
to manage both trustworthiness and verification costs.
\begin{figure}[t]
\centering\includegraphics[width=0.44\textwidth]{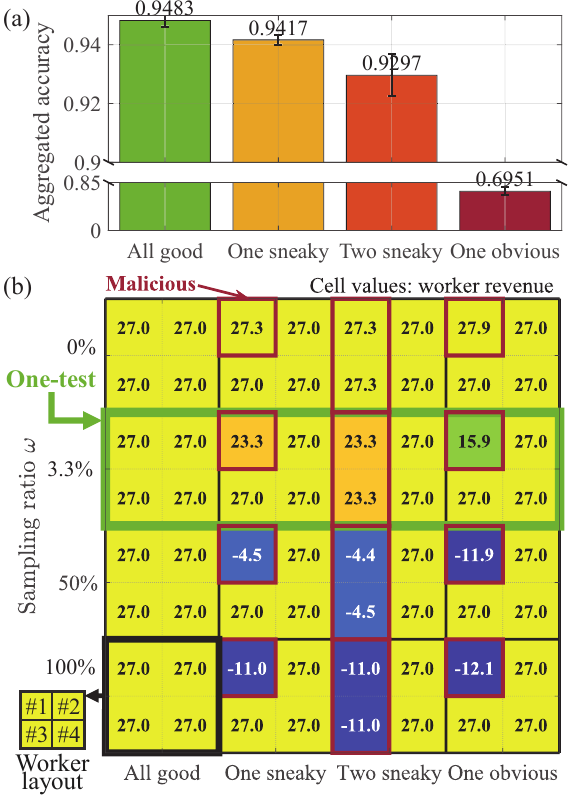}\caption{Performance of FedAvg training on the CIFAR-10 dataset under different
strategies and sampling ratios. (a) Accuracy. (b) Revenue of each
worker.}
\label{fig:7}\vspace{-1em}
\end{figure}
\begin{figure}[t]
\centering\includegraphics[width=0.44\textwidth]{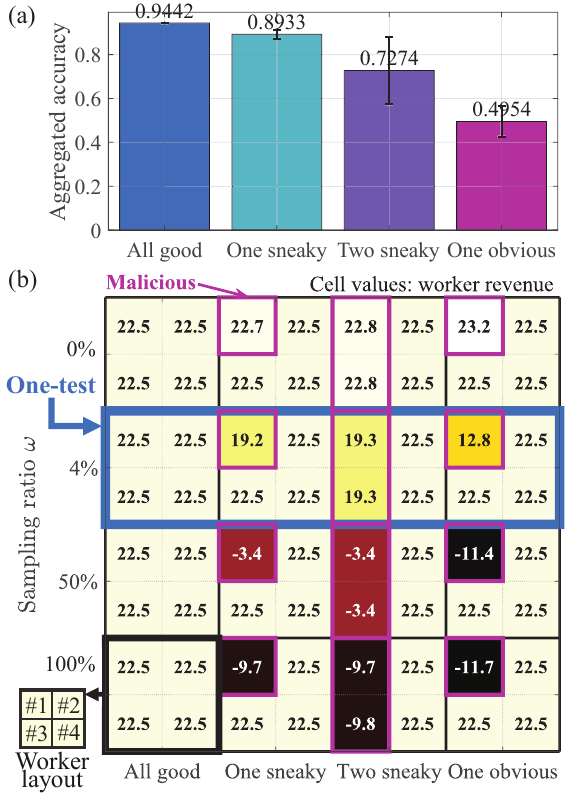}\caption{Performance of the federated LLM fine-tuning under different strategies
and sampling ratios. (a) Accuracy. (b) Revenue of each worker.}
\label{fig:8}\vspace{-1em}
\end{figure}

Furthermore, we demonstrate a FedAvg case study in Fig. \ref{fig:7}
\cite{FedAvg2017}. We set up one client and four workers on the CIFAR-10
dataset, with 30 training rounds ($m=30$) and 5 local epochs per
round. A ``bad” worker injects Gaussian noise with probability $\beta=0.1$
(“sneaky”) or $\beta=0.3$ (“obvious”) to poison a training round.
In Fig. \ref{fig:7}(a), the final accuracy decreases from 94.83\%
of the “All good” case to 94.17\%, 92.97\%, and 69.51\% under “One
sneaky” bad, “Two sneaky” bad, and “One obvious” bad cases, respectively.
The bars indicate standard errors over 10 independent runs. Fig. \ref{fig:7}(b)
shows that sampling reduces the revenue of dishonest workers while
honest workers retain the maximum payoff. Even one sampled test makes
honest execution optimal in expectation, which supports Theorem \ref{thm:onetest}.

Finally, we evaluate our framework on a large language model (LLM)
fine-tuning task with RoBERTa model and the SST-2 sentiment-classification
dataset.\footnote{Available: huggingface.co/datasets/stanfordnlp/sst2, accessed Jul.
2026.} We set up one client and four workers and run 25 rounds ($m=25$)
with 2 local epochs per round. We use the same worker configurations
as in Fig. \ref{fig:7}, and a malicious worker performs a sign-flip
attack on its local model update. As shown in Fig. \ref{fig:8}(a),
the final accuracy decreases from 94.42\% in the all-good case to
89.33\%, 72.74\%, and 49.54\% under one sneaky worker, two sneaky
workers, and one obvious bad worker, respectively. Fig. \ref{fig:8}(b)
shows that one sampled epoch already gives each malicious worker less
revenue than an honest worker. Larger sampling ratios impose stronger
penalties but add unnecessary verification costs. These results, again,
support Theorem \ref{thm:onetest} and confirm that one-test verification
remains effective across different decomposable tasks and attack strategies. 

\section{Conclusions}

In this paper, we studied how to guarantee trustworthy computing
when workers may misbehave and a client can only afford limited verification
resources. We proposed a blockchain-enabled trustworthy distributed
computing framework that couples lightweight local sampled verification
with on-chain deposits and automated settlement, and we designed a
complete workflow that specifies how tasks are delegated, sampled,
verified, and settled. We formulated the client-worker interaction
as a Stackelberg game. We identified the Nash equilibrium of the
client-worker game and showed that, for a given deposit, the client
can choose the optimal sampling ratio to obtain trustworthy service.
We further proved that the client's optimal strategy is to sample
only one sub-task, namely, the one-test-is-enough strategy, which
maximizes its expected profit while preserving correctness guarantees.
We conducted a number of experiments and proved that the proposed
framework is efficient and incentive-compatible in guaranteeing trustworthy
computation.

\bibliographystyle{IEEEtran}
\bibliography{references,IEEEabrv,IEEEfull}

\end{document}